# Hydrodynamics of a charged phantom $\mathrm{AdS}_5$ brane: transport coefficients and thermodynamic instability

**Yaroslav V. Sidorov**[1,*], **A. Sh. Tursumbekov**, **S. E. Kemelzhanova**, **D. M. Zazulin**[1]

[1]*Al-Farabi Kazakh National University, Almaty, Kazakhstan*

* Corresponding author teleporta2075@yandex.ru

**Abstract**

We consider a charged phantom planar black brane in five-dimensional anti-de Sitter spacetime in Einstein–Maxwell–Chern–Simons theory. The phantom field is characterized by the opposite sign of the gauge-field kinetic term. We investigate the background solution, horizon structure, and thermodynamic properties.

Using the fluid/gravity correspondence, we construct first-order corrections in boundary derivatives of the mass and charge parameters and the four-velocity. We consider the scalar, vector, and tensor sectors and compare the resulting expressions with those for the conventional charged $\mathrm{AdS}_5$ brane.

In the Einstein gravity model considered here, the shear viscosity to entropy density ratio remains $\eta_s/s = 1/(4\pi)$.

We compute the first-order charge current and stress tensor. In the Landau frame we derive the dispersion relations for two shear modes, two sound modes and one charge mode. On the positive-enthalpy branch, all five modes are damped at sufficiently small nonzero wavenumber, although the energy density fails to be convex. Positive charge diffusion coexists with a negative dissipative conductivity. We compare these results with those for a conventional charged brane. The analysis does not establish full dynamical stability.

## 1. Introduction

Heavy-ion collision experiments at RHIC and the LHC provide evidence for the formation of a strongly interacting medium whose properties are described by relativistic viscous hydrodynamics [1–5]. Modern analyses of experimental data using Bayesian calibration of hydrodynamic models constrain transport coefficients of the quark–gluon plasma (QGP), particularly shear and bulk viscosities [6].

One theoretical approach to studying strongly coupled systems is the AdS/CFT correspondence, proposed by Maldacena [7] and developed by Gubser, Klebanov, Polyakov, and Witten [8, 9]. Within this duality, certain four-dimensional gauge theories at strong coupling admit a five-dimensional gravitational description. Holographic models make it possible to investigate general features of thermodynamics and transport in strongly coupled media, but do not constitute a direct description of QCD.

The fluid/gravity correspondence relates the gradient expansion of boundary hydrodynamics to solutions of the gravitational equations. Bhattacharyya et al. [10] developed this procedure for an uncharged brane. Its extension to charged branes in Einstein–Maxwell–Chern–Simons theory was presented in [11, 12]; a review is given in [13]. Subsequent studies addressed the density dependence of transport coefficients and hydrodynamic modes of charged AdS solutions [14, 15], anomalous transport [16, 17], and causal formulations of first-order hydrodynamics [18].

A separate line of research concerns gravitational solutions with the opposite sign of the gauge-field kinetic term. The thermodynamics of four-dimensional phantom Einstein–Maxwell–dilaton and anti-Reissner–Nordström–AdS solutions was studied in [19, 20]; thermodynamic stability and phase structure were considered in [21], and a planar-horizon solution in [22]. These studies primarily concern geometry and equilibrium thermodynamics. The relationship between thermodynamic and dynamical stability of black branes was discussed in [23, 24]. A recent study [25] established a connection between thermodynamic stability and charge diffusion under standard assumptions, including positive entropy production. In the phantom model, the latter assumption requires separate examination.

The aim of this work is to construct first-order hydrodynamic corrections for a charged phantom $\mathrm{AdS}_5$ brane in Einstein–Maxwell–Chern–Simons theory and to determine the consequences of reversing the kinetic-term sign for boundary hydrodynamics. Following the method of [11, 12], we obtain regular radial solutions, the charge current, and the stress-energy tensor. Particular attention is paid to whether long-wavelength hydrodynamic modes can be damped when thermodynamic convexity and positivity of dissipative conductivity are violated. The phantom model is treated as a formal classical holographic model, without assuming unitarity of the dual theory or quantitative agreement with QCD.

## 2. Conventions and notation

Consider five-dimensional Einstein–Maxwell–Chern–Simons theory with a negative cosmological constant $\Lambda = -6/L^2$. Hereafter, the anti-de Sitter radius is set to unity ($L = 1$). Unlike in conventional Einstein–Maxwell theory, the sign of the electromagnetic kinetic term is reversed, corresponding to a phantom Maxwell field. This reverses the contribution of the electromagnetic sector to the Einstein equations and consequently modifies the properties of the corresponding charged black brane.

The action of the system under consideration is

$$S = \frac{1}{16\pi G_5} \int d^5x \sqrt{-g} \left[ \mathcal{R} + 12 + F_{MN}F^{MN} + \frac{4k}{3} \epsilon^{MNPQR} A_M F_{NP} F_{QR} \right]. \tag{2.1}$$

Here $G_5$ denotes the five-dimensional gravitational constant, $\mathcal{R}$ the spacetime scalar curvature, $A_M$ the gauge potential, and

$$F_{MN} = \partial_M A_N - \partial_N A_M \tag{2.2}$$

is the electromagnetic field strength tensor. The parameter $k$ determines the strength of the Chern–Simons interaction. We treat it as an arbitrary parameter; the case $k = 0$ corresponds to phantom Maxwell theory without the Chern–Simons term.

We distinguish the Chern–Simons coupling $k$ from the wavenumber $p_w$ introduced in Section 3.7. To write the vortical terms, we fix the orientations $\epsilon_{vxyz} = -1$ on the flat boundary and $\epsilon^{vxyzr} = -1/\sqrt{-g}$ in the bulk. With this choice, $l_i = \epsilon_{ijk}\, \partial_j \beta_k$ and the sign of the bulk contribution to the Maxwell equation are consistent with (3.35), (3.38), and (3.47). Reversing the relative orientation is equivalent to reversing the sign of the vortical coefficient at fixed definition of $l_i$. The spatial Levi-Civita symbol has positive orientation in the coordinate order $x, y, z$.

Variation of the action with respect to the metric and gauge field yields the following equations of motion:

$$\begin{gathered} G_{MN} - 6g_{MN} = -2 \left( F_{MK} F_N^K - \frac{1}{4} g_{MN} F_{KL} F^{KL} \right), \\ \nabla_N F^{MN} + k\, \epsilon^{MNOPQ} F_{NO} F_{PQ} = 0. \end{gathered} \tag{2.3}$$

The principal difference between the model under consideration and the conventional charged $\mathrm{AdS}_5$ brane is the opposite sign of the electromagnetic contribution on the right-hand side of the Einstein equation. This sign determines the phantom character of the solution and modifies the charge term in the blackening function, thereby affecting the horizon structure and thermodynamic properties.

We seek a solution of the equations of motion in Eddington–Finkelstein coordinates $(r, x^\mu)$, where $\mu = 0,1,2,3$. In these coordinates, the charged phantom black brane metric is written as

$$ds^2 = -2u_\mu dx^\mu dr - r^2 f(r) u_\mu u_\nu dx^\mu dx^\nu + r^2 P_{\mu\nu} dx^\mu dx^\nu, \tag{2.4}$$

and the corresponding gauge field is

$$A = -\frac{\sqrt{3}\, q}{2r^2} u_\mu dx^\mu. \tag{2.5}$$

Here $u^\mu$ is the fluid four-velocity, and the function $f(r)$ determines the horizon structure and thermodynamic properties of the solution.

The four-velocity components are given by

$$u^0 = \frac{1}{\sqrt{1 - \beta^2}}, \quad u^i = \frac{\beta_i}{\sqrt{1 - \beta^2}}, \tag{2.6}$$

where $\beta^2 = \beta_i \beta_i$, and

$$P_{\mu\nu} = \eta_{\mu\nu} + u_\mu u_\nu \tag{2.7}$$

is the projector onto spatial directions. Indices are raised and lowered using the Minkowski metric $\eta_{\mu\nu} = \text{diag}(-1,1,1,1)$. The parameters $m$ and $q$ characterize the mass and charge of the solution, respectively. For the charged phantom black brane, the blackening function is

$$f(r) = 1 - \frac{m}{r^4} - \frac{q^2}{r^6}. \tag{2.8}$$

Unlike for the conventional charged $\text{AdS}_5$ brane, the charge term enters $f(r)$ with a negative sign. This follows directly from the opposite electromagnetic contribution to the Einstein equations and changes the horizon structure and thermodynamic properties of the phantom solution.

For further calculations, it is convenient to introduce dimensionless variables

$$\rho = \frac{r}{R}, \quad M = \frac{m}{R^4}, \quad Q = \frac{q}{R^3}, \tag{2.9}$$

where $R$ denotes the outer horizon radius, defined by $f(R) = 0$.

For the phantom blackening function we obtain

$$1 - \frac{m}{R^4} - \frac{q^2}{R^6} = 0. \tag{2.10}$$

Hence the relation between mass, charge, and horizon radius is

$$m = R^4 - \frac{q^2}{R^2}. \tag{2.11}$$

In dimensionless variables, we have

$$M = \frac{m}{R^4} = 1 - \frac{q^2}{R^6}. \tag{2.12}$$

Using the definition $Q = q/R^3$, we finally obtain

$$Q^2 = 1 - M. \tag{2.13}$$

Thus, for the phantom black brane, the relation between the mass and charge parameters differs from that of the conventional charged $\text{AdS}_5$ brane, for which $Q^2 = M - 1$ holds. This difference directly follows from the opposite sign of the charge term in $f(r)$.

The Hawking temperature is determined by the surface gravity at the horizon. For the metric under consideration, it is given by

$$T = \frac{1}{4\pi}\frac{d}{dr}\left(r^2 f(r)\right)\bigg|_{r=R}. \tag{2.14}$$

For the phantom solution,

$$r^2 f(r) = r^2 - \frac{m}{r^2} - \frac{q^2}{r^4}. \tag{2.15}$$

Hence,

$$\frac{d}{dr}\left(r^2 f(r)\right) = 2r + \frac{2m}{r^3} + \frac{4q^2}{r^5}. \tag{2.16}$$

Substituting $r = R$ and using the relation

$$m = R^4 - \frac{q^2}{R^2}, \tag{2.17}$$

we obtain

$$T = \frac{R}{2\pi}(2 + Q^2). \tag{2.18}$$

Thus, unlike for the conventional charged $\mathrm{AdS}_5$ brane, where the charge contribution decreases the temperature, in the phantom case it enters with the opposite sign and increases the Hawking temperature, which remains positive for all real values of $Q$. Consequently, the charged phantom brane has no extremal limit associated with vanishing temperature.

The horizon structure likewise differs from the conventional charged case. In dimensionless variables, the blackening function is

$$f(\rho) = 1 - \frac{1 - Q^2}{\rho^4} - \frac{Q^2}{\rho^6}. \tag{2.19}$$

The horizon condition $f(\rho) = 0$ is equivalent to the equation

$$\rho^6 - (1 - Q^2)\rho^2 - Q^2 = 0. \tag{2.20}$$

Introducing the notation $y = \rho^2$, we obtain a cubic equation

$$y^3 - (1 - Q^2)y - Q^2 = 0. \tag{2.21}$$

Since $y = 1$ is a root, the polynomial can be factorized as

$$y^3 - (1 - Q^2)y - Q^2 = (y - 1)(y^2 + y + Q^2). \tag{2.22}$$

For $y > 0$, the second factor $y^2 + y + Q^2$ is positive, so the only positive root corresponds to $y = 1$, i.e., $\rho = 1$. Consequently, the phantom black brane has only one physical horizon and lacks the inner horizon characteristic of the conventional charged $\mathrm{AdS}_5$ brane. For the conventional brane, the statement concerning the inner horizon applies at nonzero charge away from extremality.

The subsequent gradient solution is constructed on the positive-mass branch $0 \leq Q^2 < 1$ ($M > 0$). The background geometry also exists outside this region at a finite positive horizon radius.

For the conventional charged $\mathrm{AdS}_5$ brane, the chemical potential and charge density are defined according to [11] as

$$\mu = 2\sqrt{3}\,QR, \quad n = \frac{\sqrt{3}\,q}{16\pi G_5}. \tag{2.23}$$

In [11], the thermodynamic normalization differs from the canonical normalization of the original five-dimensional potential. Their correspondence for the phantom brane is presented in Section 3.5.

# 3. Hydrodynamic expansion

To construct the hydrodynamic solution, we use the fluid/gravity correspondence proposed in [10] and extended to charged black branes in [11]. As in the standard approach, the background parameters $u^\mu$, $m$, and $q$ are treated as slowly varying functions of the boundary coordinates $x^\mu$. As a result, the original solution no longer satisfies the equations of motion, requiring additional corrections to the metric and gauge field.

Following [11], consider a local region near an arbitrary point $x^\mu = 0$ on the AdS boundary. A Lorentz transformation allows us to choose a reference frame in which the fluid is at rest at this point,

$$u^\mu = (1,0,0,0). \tag{3.1}$$

Taking into account the metric signature $\eta_{\mu\nu} = \mathrm{diag}(-1,1,1,1)$, this corresponds to

$$u_\mu = (-1,0,0,0), \quad u_\mu dx^\mu = -dv. \tag{3.2}$$

The mass and charge parameters and the spatial velocity components are expanded around the selected point in boundary coordinates:

$$m(x) = m_0 + x^\alpha \, \partial_\alpha m^{(0)}, \quad q(x) = q_0 + x^\alpha \, \partial_\alpha q^{(0)}, \quad \beta_i(x) = x^\alpha \, \partial_\alpha \beta_i. \tag{3.3}$$

Here $m_0$ and $q_0$ denote the parameter values at the selected spacetime point. Derivatives of the mass and charge parameters in the first-order equations refer to their local profiles before evaluation at the selected point.

Substituting these expansions into the background solution and retaining only zeroth-order derivative terms, we obtain the metric in the local rest frame

$$ds^{(0)2} = 2 \, dv \, dr - r^2 f(r) \, dv^2 + r^2 dx_i dx^i, \tag{3.4}$$

where the blackening function is defined by $f(r) = 1 - \frac{m_0}{r^4} - \frac{q_0^2}{r^6}$.

The corresponding gauge field takes the form

$$A^{(0)} = \frac{\sqrt{3} \, q_0}{2r^2} \, dv. \tag{3.5}$$

This metric represents the local solution at $x^\mu = 0$ and serves as the starting point for constructing first-order hydrodynamic corrections.

After promoting $m$, $q$, and $u^\mu$ to functions of the boundary coordinates, the original background solution no longer satisfies the Einstein–Maxwell–Chern–Simons equations. First-order derivative corrections must be added to restore the solution. The full metric and gauge field are therefore represented as

$$g_{AB} = g_{AB}^{(0)} + g_{AB}^{(1)}, \quad A_M = A_M^{(0)} + A_M^{(1)}, \tag{3.6}$$

Here $g_{AB}^{(1)}$ and $A_M^{(1)}$ contain first derivatives of the hydrodynamic variables and are determined from the linearized equations of motion.

Following [10, 11], we use the following gauge for the metric and gauge field:

$$g_{rr} = 0, \quad g_{r\mu} \propto u_\mu, \quad A_r = 0, \quad \mathrm{Tr}\left[\left(g^{(0)}\right)^{-1} g^{(1)}\right] = 0. \tag{3.7}$$

This gauge simplifies the first-order equations and allows the perturbations to be classified according to their transformation properties under the spatial rotation group $SO(3)$.

Substitution of the expansion into the equations of motion separates the first-order corrections into three independent sectors: scalar, vector, and tensor. The scalar sector contains perturbations associated with derivatives of the mass and charge parameters and the divergence of the fluid velocity. The vector sector describes spatial gradients of velocity and charge. The tensor sector describes shear deformations of the fluid and is associated with the shear viscosity coefficient.

These three sectors are considered separately below.

## 3.1. Scalar sector

Consider the scalar sector of first-order corrections. In the chosen gauge, scalar perturbations of the metric and gauge field are parametrized by three functions $h_1(r)$, $k_1(r)$, and $w_1(r)$, depending only on the radial coordinate. These functions specify scalar corrections to the metric and electromagnetic potential components:

$$\sum_i g_{ii}^{(1)} = 3r^2 h_1, \quad g_{vv}^{(1)} = \frac{k_1}{r^2}, \quad g_{vr}^{(1)} = -\frac{3}{2} h_1, \quad A_v^{(1)} = -\frac{\sqrt{3}\, w_1}{2r^2}. \tag{3.8}$$

The relation between $g_{ii}^{(1)}(r)$ and $g_{vr}^{(1)}(r)$ follows from the previously chosen gauge

$$\mathrm{Tr}\left[\left(g^{(0)}\right)^{-1} g^{(1)}\right] = 0. \tag{3.9}$$

Thus, three independent functions remain in the scalar sector: $h_1(r)$, $k_1(r)$, and $w_1(r)$.

To determine them, we solve the equations at first order in boundary derivatives, comprising constraint and dynamical equations. The scalar constraints follow from specific combinations of the Einstein and Maxwell equations. Let the Einstein equation (with all terms on the left) and the Maxwell equation with a lowered free index be denoted by

$$E_{AB} = 0, \qquad M_A = 0. \tag{3.10}$$

Then the radial projections of these equations yield three scalar constraints relating derivatives of the hydrodynamic variables to scalar perturbation functions:

$$g^{rr} E_{rv} + g^{rv} E_{vv} = 0, \tag{3.11}$$

$$g^{rr} E_{rr} + g^{rv} E_{vr} = 0, \tag{3.12}$$

$$g^{rr} M_r + g^{rv} M_v = 0. \tag{3.13}$$

Using the charge constraint (3.13), we obtain from (3.11)

$$\partial_v m^{(0)} = -\frac{4}{3} m_0\, \partial_i \beta_i. \tag{3.14}$$

This relation corresponds to energy conservation of the dual fluid at first order in the gradient expansion.

Constraint (3.12) establishes a relation between the scalar functions $h_1(r)$, $k_1(r)$, and $w_1(r)$:

$$2r^5\, \partial_i \beta_i + 12r^6 h_1 + 4q_0 w_1 + (3r^7 - m_0 r^3) h_1' - r^3 k_1' - 2q_0 r w_1' = 0. \tag{3.15}$$

Equation (3.15) determines the scalar metric correction once the remaining scalar functions have been obtained.

Constraint (3.13), following from the Maxwell equation, gives the second hydrodynamic condition:

$$\partial_v q^{(0)} = -q_0\, \partial_i \beta_i. \tag{3.16}$$

It corresponds to conservation of charge density of the dual fluid at first order in the gradient expansion. Indeed, this relation is equivalent to conservation of the boundary current

$$\partial_\mu J_{(0)}^\mu = 0. \tag{3.17}$$

Thus, the scalar constraints reproduce the boundary conservation laws for energy and charge of the dual fluid. The first constraint expresses energy conservation and the third expresses charge conservation. Equation (3.12), in turn, does not yield a new hydrodynamic conservation law but relates the scalar functions $h_1(r)$, $k_1(r)$, and $w_1(r)$.

### Dynamical equations and their solutions

After obtaining the constraint equations, the remaining scalar dynamical equations determine the radial dependence of $h_1(r)$, $k_1(r)$, and $w_1(r)$. In this sector, the scalar equations arise from the $vv$, $vr$, and $rr$ components and the trace of the spatial components of the Einstein equations, as well as the $v$ and $r$ components of the Maxwell equation. Some of these equations have already been used to constrain the hydrodynamic variables. The remaining independent equations determine the unknown first-order functions.

The simplest dynamical equation is obtained from the $rr$ component of the Einstein equations and reads

$$5h_1'(r) + rh_1''(r) = 0. \tag{3.18}$$

Multiplying (3.18) by $r^4$ gives

$$(r^5 h_1')' = 0, \quad r^5 h_1' = \text{const}. \tag{3.19}$$

The general solution is

$$h_1(r) = \frac{C_{h_1}^{(1)}}{r^4} + C_{h_1}^{(2)}, \tag{3.20}$$

where $C_{h_1}^{(1)}$ and $C_{h_1}^{(2)}$ are integration constants. The constant term $C_{h_1}^{(2)}$ corresponds to a non-normalizable metric mode and is therefore set to zero.

The second independent equation follows from the radial component $M_r = 0$ of the Maxwell equation. For the phantom brane it reads

$$6q_0 h_1'(r) - w_1'(r) + rw_1''(r) = 0. \tag{3.21}$$

The difference in relative signs compared with Eq. (3.14) of [11] is due to the opposite sign of the background gauge potential while retaining the parametrization (3.8). The overall sign of the Maxwell term cancels in the scalar Maxwell equation.

Substituting the solution for $h_1(r)$ into this equation yields

$$w_1(r) = C_{w_1}^{(1)} r^2 + C_{w_1}^{(2)} + \frac{q_0 C_{h_1}^{(1)}}{r^4}. \tag{3.22}$$

Here $C_{w_1}^{(1)}$ and $C_{w_1}^{(2)}$ are also integration constants. The constant $C_{w_1}^{(1)}$ corresponds to a non-normalizable gauge-field mode and is therefore set to zero.

The remaining function $k_1(r)$ is determined from the scalar constraint. Substitution of the solutions for $h_1(r)$ and $w_1(r)$ yields

$$k_1(r) = \frac{2}{3} r^3 \, \partial_i \beta_i - \frac{m_0 C_{h_1}^{(1)}}{r^4} - \frac{2q_0^2 C_{h_1}^{(1)}}{r^6} - \frac{2q_0 C_{w_1}^{(2)}}{r^2} + C_{k_1}. \tag{3.23}$$

The term proportional to $C_{w_1}^{(2)}$ agrees with the variation of $g_{vv}^{(0)}$ under $q_0 \mapsto q_0 - C_{w_1}^{(2)}$. The constants $C_{k_1}$ and $C_{w_1}^{(2)}$ can be absorbed into redefinitions of the mass and charge parameters. The constant $C_{h_1}^{(1)}$ can be removed by a radial coordinate redefinition

$$r \to r \left(1 + \frac{C}{r^4}\right), \tag{3.24}$$

where $C$ is an arbitrary constant. Thus, all arbitrary integration constants in the scalar sector can be set to zero.

After eliminating the integration constants, we obtain

$$h_1(r) = 0, \quad w_1(r) = 0. \tag{3.25}$$

For the remaining scalar function, we have

$$k_1(r) = \frac{2}{3} r^3 \, \partial_i \beta_i. \tag{3.26}$$

The corresponding first-order corrections to the metric and gauge field are

$$\sum_i g_{ii}^{(1)} = 0, \quad g_{vv}^{(1)} = \frac{2r}{3} \partial_i \beta_i, \quad g_{vr}^{(1)} = 0, \quad A_v^{(1)} = 0. \tag{3.27}$$

Introduce the local expansion scalar $\theta$, defined by the velocity divergence:

$$\theta = \partial_i \beta_i. \tag{3.28}$$

Consequently, the first-order scalar sector depends only on local fluid expansion. If the flow does not undergo expansion, i.e.,

$$\partial_i \beta_i = 0, \tag{3.29}$$

all first-order scalar corrections vanish:

$$h_1(r) = 0, w_1(r) = 0, k_1(r) = 0. \tag{3.30}$$

Thus, the scalar sector describes volumetric deformation of the dual fluid. On the gravitational side, this deformation appears as a correction to the metric component $g_{vv}$. In contrast, the tensor sector is associated not with expansion but with shear deformation of the flow and determines the contribution corresponding to shear viscosity. A nonzero scalar correction to the bulk metric does not imply nonzero bulk viscosity on the boundary: the latter vanishes by conformal invariance.

## 3.2. Vector sector

We now consider the first-order vector sector. Unlike the scalar sector, which describes local expansion or compression of the fluid, vector perturbations are associated with spatial gradients of velocity and of the charge parameter. This sector contains corrections responsible for spatial transport of momentum and charge.

In the chosen parametrization, vector corrections to the metric and gauge field are described by the functions $j_i^{(1)}(r)$ and $g_i^{(1)}(r)$. For the charged phantom black brane, the corresponding first-order components are

$$g_{vi}^{(1)}(r) = \left( \frac{m_0}{r^2} + \frac{q_0^2}{r^4} \right) j_i^{(1)}(r), \quad A_i^{(1)}(r) = \frac{\sqrt{3} q_0}{2r^2} j_i^{(1)}(r) + g_i^{(1)}(r). \tag{3.31}$$

Here $j_i^{(1)}(r)$ specifies the vector metric correction, and $g_i^{(1)}(r)$ describes the independent vector correction to the gauge field. The subsequent analysis determines these functions from the first-order Einstein and Maxwell equations.

### Constraint equation

The vector constraint is obtained from the following combination of the Einstein equations:

$$g^{rr} E_{ri} + g^{rv} E_{vi} = 0. \tag{3.32a}$$

For the $i$ component, we have

$$g^{rr} E_{ri} + g^{rv} E_{vi} = -\frac{\partial_i m^{(0)} + 4m_0 \partial_v \beta_i}{2r^3}. \tag{3.32b}$$

Setting this expression to zero and generalizing the result to all spatial directions, we obtain

$$\partial_i m^{(0)} = -4m_0 \partial_v \beta_i. \tag{3.33}$$

This relation is the first-order vector constraint and corresponds to momentum conservation of the dual fluid on the AdS boundary.

## Dynamical equations and their solutions

In the vector sector, dynamical equations are obtained from the $ri$ and $vi$ components of the Einstein equations and the $i$ component of the Maxwell equation. One linear combination of the $ri$ and $vi$ components has already been used as a constraint. Therefore, to determine $j_i(r)$ and $g_i(r)$ it suffices to consider the remaining independent dynamical equations.

The dynamical equation obtained from the $vi$ component of the Einstein equations is

$$
\begin{gathered}
4\sqrt{3}q_0 r^2 (q_0^2 + m_0 r^2 - r^6) g_i'(r) \\
- [q_0^4 + 3m_0 r^4 (m_0 - r^4) + q_0^2 (4m_0 r^2 - r^6)] j_i'(r) \\
+ r[q_0^4 + m_0 r^4 (m_0 - r^4) + q_0^2 (2m_0 r^2 - r^6)] j_i''(r) \\
= r^4 \left[ r^2 \partial_i m^{(0)} + (-3q_0^2 + m_0 r^2 + 3r^6) \partial_v \beta_i \right].
\end{gathered}
\tag{3.34}
$$

The dynamical equation obtained from the $i$ component of the Maxwell equation is written as

$$
\begin{gathered}
-2(3q_0^2 r^2 + m_0 r^4 + 3r^8) g_i'(r) + \sqrt{3}q_0 (-5q_0^2 - 3m_0 r^2 + r^6) j_i'(r) \\
+ r(q_0^2 + m_0 r^2 - r^6) \left[ 2r^2 g_i''(r) + \sqrt{3}q_0 j_i''(r) \right] \\
= \sqrt{3}r^4 \left( \partial_i q^{(0)} + q_0 \partial_v \beta_i \right) + 24k q_0^2 r l_i,
\end{gathered}
\tag{3.35}
$$

where $l_i = \epsilon_{ijk} \partial_j \beta_k$ denotes the vortical part of the velocity field. These two equations form a coupled system for $j_i(r)$ and $g_i(r)$. We use the Einstein equation to eliminate $g_i(r)$ from the Maxwell equation, yielding a single differential equation for $j_i(r)$.

For an arbitrary function $j_i(r)$, the dynamical Einstein equation can be solved for $g_i'(r)$. Using the vector constraint yields a more compact expression:

$$
g_i'(r) = \frac{-3r^4 \partial_v \beta_i + (q_0^2 + 3m_0 r^2) j_i'(r) - r(q_0^2 + m_0 r^2) j_i''(r)}{4\sqrt{3}q_0 r^2}.
\tag{3.36}
$$

Integration of this expression gives

$$
g_i^{(1)}(r) = \left( C_g \right)_i + \frac{1}{4\sqrt{3}q_0} \left( -r^3 \partial_v \beta_i + 4m_0 j_i^{(1)}(r) - \frac{m_0 r^2 + q_0^2}{r} \frac{dj_i^{(1)}(r)}{dr} \right).
\tag{3.37}
$$

The constant $\left( C_g \right)_i$ corresponds to a non-normalizable gauge-field mode and is therefore set to zero.

Substituting the expression for $g_i'(r)$ and its radial derivative $g_i''(r)$ into the $i$ component of the Maxwell equation yields a single third-order differential equation for $j_i(r)$:

$$
\begin{gathered}
\left[ 35q_0^4 - 5q_0^2 r^2 (r^4 - 6m_0) + 3m_0 r^4 (m_0 + 3r^4) \right] j_i'(r) \\
+ r[-11q_0^4 - q_0^2 (14m_0 r^2 - 5r^6) - m_0 r^4 (3m_0 + r^4)] j_i''(r) \\
- r^2 (q_0^2 + m_0 r^2)(r^6 - m_0 r^2 - q_0^2) j_i'''(r) \\
= \frac{1}{\sqrt{3}} \left[ -6\sqrt{3}q_0 r^4 \partial_i q^{(0)} + 3\sqrt{3}r^4 (5r^6 - m_0 r^2 - q_0^2) \partial_v \beta_i - 144k q_0^3 r l_i \right].
\end{gathered}
\tag{3.38}
$$

Regularity at the horizon excludes one of the three homogeneous modes of Eq. (3.38). The two remaining independent modes are

$$
j_1(r) = 1, \quad j_2(r) = \frac{r^2}{\frac{m_0}{r^2} + \frac{q_0^2}{r^4}}.
\tag{3.39}
$$

Near the horizon, the Frobenius indicial equation for the perturbation exponent $\lambda$ is $\lambda(\lambda - 1)^2 = 0$. The third mode contains a term $(r - R)\ln(r - R)$; its radial derivative and the corresponding function $g_i$ are singular. This mode is therefore excluded.

After isolating the source combination $\partial_i q^{(0)} + 3q_0\,\partial_v\beta_i$, the particular solution corresponding to the remaining contribution $\partial_v\beta_i$ is

$$\frac{r\ \partial_v\beta_i}{\frac{m_0}{r^2} + \frac{q_0^2}{r^4}}. \tag{3.40}$$

The charge source and the additional contribution proportional to $\partial_v\beta_i$ combine into

$$\partial_i q^{(0)} + 3q_0\,\partial_v\beta_i. \tag{3.41}$$

This combination enters the solution through the function $F_{1,\mathrm{ph}}(\rho, M)$, defined as

$$F_{1,\mathrm{ph}}(\rho, M) = \frac{1}{3} f_{\mathrm{ph}}(\rho) \int_{\rho}^{\infty} \frac{dp}{f_{\mathrm{ph}}(p)^2} \left( \frac{1}{p^8} - \frac{3}{4p^7} \left( 1 + \frac{1}{M} \right) \right), \tag{3.42}$$

where $f_{\mathrm{ph}}(\rho) = 1 - \frac{M}{\rho^4} - \frac{Q^2}{\rho^6}, \quad \rho = \frac{r}{R}, \quad M = \frac{m_0}{R^4}, Q^2 = \frac{q_0^2}{R^6}.$

The vortical contribution associated with the Chern–Simons term is proportional to $l_i = \epsilon_{ijk}\partial_j\beta_k$.

The full solution for the vector correction $j_i^{(1)}(r)$ is thus written as

$$\begin{gathered} j_i^{(1)}(r) = \left(C_j^1\right)_i + \left(C_j^2\right)_i \frac{r^6}{m_0 r^2 + q_0^2} + \frac{r^5\,\partial_v\beta_i}{m_0 r^2 + q_0^2} + \frac{\sqrt{3}kq_0^3 l_i}{m_0\left(m_0 r^2 + q_0^2\right)} \\ - \frac{6r^6 q_0\left(\partial_i q^{(0)} + 3q_0\,\partial_v\beta_i\right)}{R^7\left(m_0 r^2 + q_0^2\right)} F_{1,\mathrm{ph}}\left(\frac{r}{R}, \frac{m_0}{R^4}\right). \end{gathered} \tag{3.43}$$

Here $\left(C_j^1\right)_i$ and $\left(C_j^2\right)_i$ are arbitrary integration constants. The constant $\left(C_j^2\right)_i$ corresponds to a non-normalizable metric mode and is therefore set to zero. The constant $\left(C_j^1\right)_i$ can be absorbed into a redefinition of the fluid velocity and is also set to zero.

Substituting the solution for $j_i^{(1)}(r)$ into the expression for $g_i^{(1)}(r)$, we obtain

$$\begin{gathered} g_i^{(1)}(r) = -\frac{\sqrt{3}r^3 q_0}{2\left(m_0 r^2 + q_0^2\right)}\,\partial_v\beta_i + \frac{3kq_0^2}{2\left(m_0 r^2 + q_0^2\right)}\,l_i \\ + \frac{\sqrt{3}r^4}{2R^8} \left[ rF_{1,\mathrm{ph}}^{(1,0)} + \frac{6R\,q_0^2}{m_0 r^2 + q_0^2} F_{1,\mathrm{ph}} \right] \left(\partial_i q^{(0)} + 3q_0\,\partial_v\beta_i\right). \end{gathered} \tag{3.44}$$

We use the notation

$$F_{1,\mathrm{ph}} = F_{1,\mathrm{ph}}\left(\frac{r}{R}, \frac{m_0}{R^4}\right), \quad F_{1,\mathrm{ph}}^{(1,0)} = F_{1,\mathrm{ph}}^{(1,0)}\left(\frac{r}{R}, \frac{m_0}{R^4}\right). \tag{3.45}$$

The superscript $(1,0)$ denotes the derivative with respect to the first argument at fixed $M$. In (3.44) we used $q_0^2 = R^2(R^4 - m_0)$, retaining the sign of $q_0$ in the term linear in charge.

Substituting the solutions for $j_i^{(1)}(r)$ and $g_i^{(1)}(r)$, we obtain the first-order vector corrections to the metric and gauge field:

$$g_{vi}^{(1)}(r) = r\,\partial_v\beta_i + \frac{\sqrt{3}kq_0^3}{m_0 r^4} l_i - \frac{6r^2 q_0}{R^7}\left(\partial_i q^{(0)} + 3q_0\,\partial_v\beta_i\right) F_{1,\mathrm{ph}}\left(\frac{r}{R}, \frac{m_0}{R^4}\right). \tag{3.46}$$

The corresponding gauge-field correction is

$$A_i^{(1)}(r) = \frac{\sqrt{3}r^5}{2R^8} F_{1,\mathrm{ph}}^{(1,0)}\left(\frac{r}{R}, \frac{m_0}{R^4}\right)\left(\partial_i q^{(0)} + 3q_0\,\partial_v\beta_i\right) + \frac{3kq_0^2}{2m_0 r^2}\,l_i. \tag{3.47}$$

Substituting the solutions (3.46) and (3.47), taking into account the parametrization (3.31) and the constraint (3.33), makes both residuals of Eqs. (3.34) and (3.35) vanish. The verification uses the following identity and its radial derivatives:

$$\partial_\rho F_{1,\mathrm{ph}} = \frac{\partial_\rho f_{\mathrm{ph}}}{f_{\mathrm{ph}}} F_{1,\mathrm{ph}} - \frac{N(\rho)}{3 f_{\mathrm{ph}}},$$

where

$$N(\rho) = \frac{1}{\rho^8} - \frac{3}{4\rho^7}\left(1 + \frac{1}{M}\right).$$

For $0 < M \leq 1$, the denominator $m_0 r^2 + q_0^2$ does not vanish in the exterior of the brane. The neutral case $q_0 = 0$ is understood as the limit of the finite corrections (3.46) and (3.47); the intermediate representation (3.36) and (3.37), involving division by $q_0$, is not used directly at this point.

To investigate regularity of the vector solution at the horizon, we write the integrand in (3.42) as

$$I(p) = \frac{G(p)}{(p-1)^2},$$

where

$$G(p) = \frac{p^4 - \frac{3}{4}p^5\left(1 + \frac{1}{M}\right)}{(p+1)^2(p^4 + p^2 + 1 - M)^2}$$

We split the integrand into two parts:

$$I(p) = \frac{G(1)}{(p-1)^2} + \frac{G(p) - G(1)}{(p-1)^2}.$$

Direct evaluation gives

$$G(1) = -\frac{1}{16M(3-M)}, \quad G'(1) = 0.$$

Because the condition $G'(1) = 0$ is satisfied, the second part of the integrand has a finite limit at the horizon. The divergence of the integral of the first part is fully compensated by the external factor $f_{\mathrm{ph}}(\rho)$. In this case,

$$\lim_{\rho \to 1^+} F_{1,\mathrm{ph}}(\rho, M) = -\frac{1}{24M}.$$

The first radial derivative of $F_{1,\mathrm{ph}}(\rho, M)$ also has a finite limit at $\rho \to 1^+$.

Thus, the function $F_{1,\mathrm{ph}}$ and its first radial derivative are regular at the nonextremal horizon for $0 < M \leq 1$.

## 3.3. Tensor sector

The tensor part of the first-order metric correction is parametrized by the function $\alpha_{ij}^{(1)}(r)$:

$$g_{ij}^{(1)}(r) = r^2 \alpha_{ij}^{(1)}(r). \tag{3.48}$$

In the tensor sector, the gauge field has no independent tensor components, so a single dynamical equation for $\alpha_{ij}^{(1)}(r)$ remains. From the $ij$ component of the Einstein equations for the charged phantom $\mathrm{AdS}_5$ brane, we obtain

$$r(r^6 - m_0 r^2 - q_0^2)\frac{d^2 \alpha_{ij}^{(1)}}{dr^2} - (-5r^6 + m_0 r^2 - q_0^2)\frac{d\alpha_{ij}^{(1)}}{dr} = -6r^4 \sigma_{ij}^{(0)}. \tag{3.49}$$

The shear tensor is defined by

$$\sigma_{ij}^{(0)} = \frac{1}{2}\left(\partial_i \beta_j^{(0)} + \partial_j \beta_i^{(0)}\right) - \frac{1}{3}\partial_k \beta_k^{(0)} \delta_{ij}. \tag{3.50}$$

The physical solution is selected by imposing regularity at the horizon and normalizability at the boundary. It is therefore convenient to write the tensor correction as

$$\alpha_{ij}^{(1)}(r) = \frac{2}{R} F_{2,\text{ph}}\left(\frac{r}{R}, \frac{m_0}{R^4}, \frac{q_0}{R^3}\right)\sigma_{ij}^{(0)}. \tag{3.51}$$

Correspondingly,

$$g_{ij}^{(1)}(r) = \frac{2r^2}{R} F_{2,\text{ph}}\left(\frac{r}{R}, \frac{m_0}{R^4}, \frac{q_0}{R^3}\right)\sigma_{ij}^{(0)}. \tag{3.52}$$

The function $F_{2,\text{ph}}$ is defined as the solution of the radial equation

$$r(r^6 - m_0 r^2 - q_0^2)\frac{d^2 F_{2,\text{ph}}}{dr^2} - (-5r^6 + m_0 r^2 - q_0^2)\frac{dF_{2,\text{ph}}}{dr} = -3Rr^4. \tag{3.53}$$

In dimensionless variables $\rho = \frac{r}{R}, \quad M = \frac{m_0}{R^4}, \quad Q^2 = \frac{q_0^2}{R^6},$ , this solution can be represented in integral form:

$$F_{2,\text{ph}}(\rho, M, Q) = \int_{\rho}^{\infty} \frac{p(p^3 - 1)}{p^6 - Mp^2 - Q^2}\, dp. \tag{3.54}$$

The tensor function (3.54) is regular because the numerator and denominator have a common zero at $\rho = 1$.

Using the phantom brane horizon condition $M + Q^2 = 1$, we also obtain

$$F_{2,\text{ph}}(\rho, M) = \int_{\rho}^{\infty} \frac{p(p^3 - 1)}{p^6 - Mp^2 - (1 - M)}\, dp. \tag{3.55}$$

To investigate regularity of the tensor solution at the horizon, we factorize the numerator and denominator of the integrand:

$$p(p^3 - 1) = p(p - 1)(p^2 + p + 1).$$

$$p^6 - Mp^2 - (1 - M) = (p - 1)(p + 1)(p^4 + p^2 + 1 - M).$$

Canceling the common factor $p - 1$, we obtain

$$F_{2,\text{ph}}(\rho, M) = \int_{\rho}^{\infty} \frac{p(p^2 + p + 1)}{(p + 1)(p^4 + p^2 + 1 - M)}\, dp.$$

At the horizon, the integrand has a finite limit:

$$\lim_{p \to 1^+} \frac{p(p^2 + p + 1)}{(p + 1)(p^4 + p^2 + 1 - M)} = \frac{3}{2(3 - M)}.$$

For $0 < M \leq 1$, the denominator of the transformed integrand does not vanish in the exterior of the brane. At infinity, the integrand decays as $p^{-2}$, ensuring convergence of the integral.

Differentiating the integral expression with respect to its lower integration limit gives

$$\frac{\partial F_{2,\text{ph}}}{\partial \rho} = -\frac{\rho(\rho^2 + \rho + 1)}{(\rho + 1)(\rho^4 + \rho^2 + 1 - M)}.$$

Consequently,

$$\lim_{\rho \to 1^+} \frac{\partial F_{2,\text{ph}}}{\partial \rho} = -\frac{3}{2(3 - M)}.$$

Thus, the tensor function $F_{2,\text{ph}}$ and its first radial derivative are regular at the horizon for $0 < M \leq 1$.

## 3.4. Global first-order metric and gauge field

Combining the results of the scalar, vector, and tensor sectors, we obtain the global first-order solution for the charged phantom $\mathrm{AdS}_5$ black brane. The metric is written as

$$
\begin{gathered}
ds^2 = g_{AB}dx^A dx^B = -2u_\mu dx^\mu dr - r^2 V_{\mathrm{ph}} u_\mu u_\nu dx^\mu dx^\nu + r^2 P_{\mu\nu} dx^\mu dx^\nu \\
-2r u_\mu dx^\mu \left( u^\lambda \partial_\lambda u_\nu - \frac{\partial_\lambda u^\lambda}{3} u_\nu \right) dx^\nu + \frac{2r^2}{R} F_{2,\mathrm{ph}}(\rho, M) \sigma_{\mu\nu} dx^\mu dx^\nu \\
-2u_\mu dx^\mu \left[ \frac{\sqrt{3}kq^3}{mr^4} l_\nu - \frac{6qr^2}{R^7} F_{1,\mathrm{ph}}(\rho, M) P_\nu^\lambda \mathcal{D}_\lambda q \right] dx^\nu + O(\partial^2).
\end{gathered}
\tag{3.56}
$$

The gauge field is

$$
A = -\frac{\sqrt{3}q}{2r^2} u_\mu dx^\mu + \frac{\sqrt{3}r^5}{2R^8} F_{1,\mathrm{ph}}^{(1,0)}(\rho, M) P_\mu^\lambda \mathcal{D}_\lambda q \, dx^\mu + \frac{3kq^2}{2mr^2} l_\mu dx^\mu + O(\partial^2). \tag{3.57}
$$

Here

$$
\begin{gathered}
V_{\mathrm{ph}}(r) = 1 - \frac{m}{r^4} - \frac{q^2}{r^6}, \quad P_{\mu\nu} = \eta_{\mu\nu} + u_\mu u_\nu, \\
\sigma_{\mu\nu} = P_\mu^\alpha P_\nu^\beta \partial_{(\alpha} u_{\beta)} - \frac{1}{3} P_{\mu\nu} \partial_\alpha u^\alpha, \quad l_\mu = \epsilon_{\mu\nu\lambda\rho} u^\nu \partial^\lambda u^\rho.
\end{gathered}
\tag{3.58}
$$

Taking into account the horizon condition $M + Q^2 = 1$, the functions $F_{1,\mathrm{ph}}$ and $F_{2,\mathrm{ph}}$ will henceforth be written as functions of two arguments: $(\rho, M)$.

The function $F_{1,\mathrm{ph}}$ is defined by

$$
F_{1,\mathrm{ph}}(\rho, M) = \frac{1}{3} f_{\mathrm{ph}}(\rho) \int_\rho^\infty \frac{dp}{f_{\mathrm{ph}}(p)^2} \left[ \frac{1}{p^8} - \frac{3}{4p^7} \left( 1 + \frac{1}{M} \right) \right], \tag{3.59}
$$

where $f_{\mathrm{ph}}(\rho) = 1 - \frac{M}{\rho^4} - \frac{1-M}{\rho^6}$.

The derivative $F_{1,\mathrm{ph}}^{(1,0)}$ denotes differentiation with respect to the first argument. $F_{1,\mathrm{ph}}^{(1,0)}(\rho, M) = \frac{\partial F_{1,\mathrm{ph}}(\rho, M)}{\partial \rho}$.

The tensor function is given by the integral

$$
F_{2,\mathrm{ph}}(\rho, M) = \int_\rho^\infty \frac{p(p^3 - 1)}{p^6 - Mp^2 - (1 - M)} \, dp. \tag{3.60}
$$

The Weyl-covariant derivative of the charge parameter $q$, with conformal weight 3, is defined according to [11]:

$$
\mathcal{D}_\lambda q = \partial_\lambda q + 3q \mathcal{A}_\lambda^W,
$$

where the Weyl connection for a flat boundary metric is

$$
\mathcal{A}_\lambda^W = u^\alpha \partial_\alpha u_\lambda - \frac{1}{3} (\partial_\alpha u^\alpha) u_\lambda.
$$

The projection of this derivative onto directions orthogonal to the fluid four-velocity takes the form

$$
P_\mu^\lambda \mathcal{D}_\lambda q = P_\mu^\lambda \partial_\lambda q + 3q u^\lambda \partial_\lambda u_\mu.
$$

In the local rest frame, this expression reproduces the combination of charge gradient and acceleration obtained in the vector sector:

$$
P_i^\lambda \mathcal{D}_\lambda q = \partial_i q^{(0)} + 3q_0 \partial_v \beta_i^{(0)}. \tag{3.61}
$$

## 3.5. Boundary charge current and transport coefficients

The boundary charge current is determined by varying the phantom action (2.1) with respect to the gauge field. Under the chosen boundary conditions, the Chern–Simons term does not yield a separate finite surface contribution; the vortical response is already incorporated into the vector-sector solution. The extraction of the current and the role of the anomalous vortical response are compared with [11, 12, 16]; the connection between radial flux and transport is discussed in [26]. The boundary value of the gauge potential is set to zero; in the presence of a nonzero external source, the consistent and covariant anomalous currents must be distinguished.

The canonical radial flux is

$$\Pi^{\mu}_{\text{can}}(r) = \frac{4}{16\pi G_5}\sqrt{-g}\,F^{r\mu}. \tag{3.62}$$

In the local rest frame, including corrections to the inverse metric, we obtain

$$\begin{gathered} \sqrt{-g}\,F^{ri} = r^3 f_{\text{ph}}(r)\,\partial_r A_i^{(1)} \\ -\frac{\sqrt{3}}{2r}\left(\partial_i q^{(0)} + q_0\,\partial_v \beta_i\right) - \frac{\sqrt{3}q_0}{r^2}\,g_{vi}^{(1)}. \end{gathered} \tag{3.63}$$

The terms involving boundary derivatives and the vector metric correction vanish as $r \to \infty$. Define $D_i = \partial_i q^{(0)} + 3q_0\,\partial_v \beta_i$. The integral representation (3.42) yields

$$F_{1,\text{ph}}(\rho, M) = -\frac{1 + M^{-1}}{24\rho^6} + \frac{1}{21\rho^7} + O(\rho^{-10}), \tag{3.64}$$

$$F_{1,\text{ph}}^{(1,0)}(\rho, M) = \frac{1 + M^{-1}}{4\rho^7} - \frac{1}{3\rho^8} + O(\rho^{-11}). \tag{3.65}$$

Substituting the asymptotic expansion into the solution (3.47), we find

$$\begin{gathered} A_i^{(1)}(r) = \frac{1}{r^2}\left[\frac{\sqrt{3}}{8R}\left(1 + \frac{R^4}{m_0}\right)D_i + \frac{3kq_0^2}{2m_0}\,l_i\right] \\ -\frac{\sqrt{3}}{6r^3}\,D_i + O(r^{-6}). \end{gathered} \tag{3.66}$$

Substituting (3.66) into (3.62), using (3.63) and taking $r \to \infty$, we obtain the spatial current. Here $A_i^{[2]}$ denotes the coefficient of $r^{-2}$ in (3.66).

$$\begin{gathered} J^i_{\text{can}} = -\frac{A_i^{[2]}}{2\pi G_5} \\ = -\frac{\sqrt{3}}{16\pi G_5 R}\left(1 + \frac{R^4}{m_0}\right)D_i - \frac{3kq_0^2}{4\pi G_5 m_0}\,l_i. \end{gathered} \tag{3.67}$$

For the background field, the canonical charge density is

$$n_{\text{can}} = \lim_{r \to \infty} \Pi^{v}_{\text{can}} = \frac{\sqrt{3}q_0}{4\pi G_5}. \tag{3.68}$$

To compare the thermodynamic and hydrodynamic properties of phantom and conventional charged branes directly, we adopt the normalization of the chemical potential used in [11]:

$$\mu_{\text{ph}} = \frac{2\sqrt{3}q_0}{R^2}.$$

This normalization differs from the canonical normalization of the chemical potential, defined by the difference between the gauge potential at the boundary and at the horizon:

$$\mu_{\text{can}} = A_v(\infty) - A_v(R) = -\frac{\sqrt{3}q_0}{2R^2}.$$

Consequently

$$\mu_{\text{ph}} = -4\mu_{\text{can}}.$$

This redefinition corresponds to rescaling the boundary gauge source by a factor of $-4$. The conjugate charge current transforms with the inverse factor:

$$J^{\mu}_{\text{ph}} = -\frac{1}{4}J^{\mu}_{\text{can}}.$$

This normalization preserves the product of the chemical potential and charge density

$$\mu_{\text{ph}}n_{\text{ph}} = \mu_{\text{can}}n_{\text{can}}.$$

This is consistent with the first law of thermodynamics discussed in Section 4.

In this normalization, the charge density and spatial current are

$$n_{\text{ph}} = -\frac{\sqrt{3}q_0}{16\pi G_5}, \tag{3.69}$$

$$\begin{aligned} J^{i}_{\text{ph}} = \frac{\sqrt{3}}{64\pi G_5 R}\left(1 + \frac{R^4}{m_0}\right)\left(\partial_i q^{(0)} + 3q_0\,\partial_v\beta_i\right) \\ + \frac{3kq_0^2}{16\pi G_5 m_0}\,l_i. \end{aligned} \tag{3.70}$$

Expressing the spatial current in terms of its gradient and vortical parts, we obtain

$$J^{i}_{\text{ph}} = -\mathcal{D}_{\text{ph}}\left(\partial_i n_{\text{ph}} + 3n_{\text{ph}}\,\partial_v\beta_i\right) + \xi_{\text{ph}}l_i, \tag{3.71}$$

$$\mathcal{D}_{\text{ph}} = \frac{1 + M}{4RM} = \frac{2 - Q^2}{4R\left(1 - Q^2\right)}, \quad \xi_{\text{ph}} = \frac{3kq_0^2}{16\pi G_5 m_0}. \tag{3.72}$$

The quantity $\mathcal{D}_{ph}$ is defined as the coefficient of the combination of the density gradient and acceleration on the $M > 0$ ($0 \leq Q^2 < 1$) branch. Its interpretation as a diffusion constant is established in Section 3.7.

## 3.6. Components of the boundary stress-energy tensor

The boundary stress-energy tensor of the dual fluid is determined using the renormalized Brown–York tensor [27] and holographic renormalization [28, 29]. For the flat $\text{AdS}_5$ boundary, in our conventions, we have

$$T^{\mu}_{\nu} = -\frac{1}{8\pi G_5}\lim_{r\to\infty} r^4\left(K^{\mu}_{\nu} - K\delta^{\mu}_{\nu} + 3\delta^{\mu}_{\nu}\right). \tag{3.73}$$

Here $K^{\mu}_{\nu}$ is the mixed extrinsic curvature tensor of a hypersurface of constant $r$, and $K = K^{\mu}_{\mu}$ is its trace. The indices $\mu, \nu$ refer to the four boundary coordinates.

The covariant components of the outward unit normal, pointing toward increasing radial coordinate, are

$$n_A = \frac{\delta^r_A}{\sqrt{g^{rr}}}.$$

The extrinsic curvature follows from the covariant derivative of this normal,

$$K_{\mu\nu} = \nabla_\mu n_\nu = \partial_\mu n_\nu - \Gamma^A_{\mu\nu} n_A = -\frac{\Gamma^r_{\mu\nu}}{\sqrt{g^{rr}}}.$$

Equivalently, the extrinsic curvature is half the Lie derivative of the induced metric along the unit normal,

$$K_{\mu\nu} = \frac{1}{2}\mathcal{L}_{\hat{n}}\gamma_{\mu\nu}.$$

To obtain the mixed components, we raise the first index with the inverse induced metric

$$K^\mu_\nu = \gamma^{\mu\alpha}K_{\alpha\nu}.$$

For the background metric (2.4) this gives

$$K^v_v = \sqrt{f_{\mathrm{ph}}} + \frac{r f'_{\mathrm{ph}}}{2\sqrt{f_{\mathrm{ph}}}}, \qquad K^i_j = \sqrt{f_{\mathrm{ph}}}\,\delta^i_j,$$

where a prime denotes differentiation with respect to $r$.

In pure AdS, the mixed extrinsic curvature is the identity tensor and its trace is four. The counterterm $+3\delta^\mu_\nu$ in (3.73) cancels the background contribution.

Including the first-order tensor correction (3.52) and expanding the phantom blackening function gives

$$K^v_v = 1 + \frac{3m_0}{2r^4} + O(r^{-6}), \quad K^i_j = \left(1 - \frac{m_0}{2r^4}\right)\delta^i_j + \frac{R^3}{r^4}\sigma_j{}^i + \cdots \tag{3.74}$$

Equations (3.46) and (3.64) imply $g^{(1)}_{vi} = r\,\partial_v\beta_i + O(r^{-4})$. In the mixed components of the extrinsic curvature, the leading terms of order $r^{-1}$ cancel because

$$\frac{2g^{(1)}_{vi}}{r} - \partial_r g^{(1)}_{vi} - \partial_v\beta_i = O(r^{-5}).$$

The remaining terms containing spatial derivatives of the background blackening function also make no finite contribution at the boundary. Thus

$$K^v_i = O(r^{-5}), \qquad K^i_v = O(r^{-5}).$$

Multiplying by $r^4$ and taking the limit $r \to \infty$, we find in the local rest frame

$$T^v_i = T^i_v = 0.$$

The scalar correction (3.27) likewise leaves the energy density and pressure unchanged to first order. Terms of order $(\partial_i\beta_i)/r$ cancel in the mixed extrinsic curvature. Together with the absence of a scalar correction to the charge density, this is consistent with the Landau frame and our parametrization of local equilibrium.

Since the shear tensor is traceless, $\sigma_i{}^i = 0$, the terms of order $r^{-4}$ cancel in the trace of the extrinsic curvature,

$$K = K^v_v + K^i_i = 4 + o(r^{-4})$$

to the order retained in the gradient expansion.

Substituting these asymptotic expressions into (3.73), cancelling the constant terms and taking the boundary limit yields, in the local rest frame,

$$T^v_v = -\frac{3m_0}{16\pi G_5},$$

$$T^i_j = \frac{m_0}{16\pi G_5}\delta^i_j - \frac{R^3}{8\pi G_5}\sigma_j{}^i, \qquad T^v_i = T^i_v = 0.$$

Restoring covariance, we obtain

$$T_{\mu\nu}^{\text{ph}} = \frac{m_0}{16\pi G_5}\left(\eta_{\mu\nu} + 4u_\mu u_\nu\right) - \frac{R^3}{8\pi G_5}\sigma_{\mu\nu} + O(\partial^2).$$

Compare this expression with the standard Landau-frame constitutive relation for a relativistic fluid,

$$\begin{gathered} T_{\mu\nu} = (\varepsilon + p)u_\mu u_\nu + p\eta_{\mu\nu} - 2\eta_s\sigma_{\mu\nu} \\ -\zeta P_{\mu\nu}\,\partial_\alpha u^\alpha + O(\partial^2), \end{gathered}$$

where $p$ is the pressure, $\varepsilon$ is the energy density, and $\eta_s$ and $\zeta$ are the shear and bulk viscosities, respectively.

Matching the coefficients gives the boundary stress tensor in hydrodynamic form,

$$T_{\mu\nu}^{\text{ph}} = p\left(\eta_{\mu\nu} + 4u_\mu u_\nu\right) - 2\eta_s\sigma_{\mu\nu} + O(\partial^2), \tag{3.75}$$

where

$$p = \frac{m_0}{16\pi G_5}, \quad \varepsilon = 3p, \quad \eta_s = \frac{R^3}{16\pi G_5}, \quad \zeta = 0. \tag{3.76}$$

Using the entropy density and the tracelessness of the shear tensor, we obtain

$$s = \frac{R^3}{4G_5}, \quad \frac{\eta_s}{s} = \frac{1}{4\pi}, \quad T_\mu^\mu = 0 + O(\partial^2). \tag{3.77}$$

Thus, reversing the sign of the Maxwell kinetic term preserves the conformal equation of state, vanishing bulk viscosity and the ratio $\eta_s/s = 1/(4\pi)$ characteristic of this class of Einstein gravity models [26, 30].

## 3.7. Hydrodynamic modes and long-wavelength stability

In the absence of external sources, the boundary conservation laws are

$$\partial_\mu T^{\mu\nu} = 0, \quad \partial_\mu J^\mu = 0.$$

Define $w = \varepsilon + p = m_0/(4\pi G_5)$ and consider linear perturbations of a homogeneous fluid at rest proportional to $e^{-i\omega v + ip_w x}$, where $p_w$ is a real wavenumber. With this convention, damped modes have $\text{Im}\omega < 0$. We use the standard linearization of hydrodynamics [14, 15, 31].

For a transverse perturbation $\delta u_y$, Eq. (3.75) gives $T^{vy} = w\delta u_y$ and $T^{xy} = -\eta_s\,\partial_x\delta u_y$. Momentum conservation then gives

$$w\,\partial_v\delta u_y - \eta_s\,\partial_x^2\delta u_y = 0.$$

Both transverse modes therefore have the dispersion relation

$$\omega_{\text{sh}} = -iD_\eta p_w^2 + O(p_w^3), \quad D_\eta = \frac{\eta_s}{w} = \frac{1}{4RM}. \tag{3.78}$$

For longitudinal perturbations $\delta\varepsilon, \delta u_x$, the equation of state $\delta p = \delta\varepsilon/3$ yields

$$\partial_v\delta\varepsilon + w\,\partial_x\delta u_x = 0,$$

$$w\,\partial_v\delta u_x + \frac{1}{3}\partial_x\delta\varepsilon - \frac{4}{3}\eta_s\,\partial_x^2\delta u_x = 0.$$

After a Fourier transform, the condition for a nontrivial solution becomes

$$\omega^2 + i\frac{4\eta_s}{3w}p_w^2\omega - \frac{1}{3}p_w^2 = 0.$$

Expanding the roots at small wavenumber gives the two sound modes,

$$\omega_\pm = \pm\frac{p_w}{\sqrt{3}} - i\Gamma_s p_w^2 + O(p_w^3), \quad \Gamma_s = \frac{2\eta_s}{3w} = \frac{1}{6RM}. \tag{3.79}$$

At fixed horizon radius $R$, the shear viscosity $\eta_s = R^3/(16\pi G_5)$ is independent of the charge. The charge dependence of $D_\eta$ and $\Gamma_s$ therefore comes entirely from the enthalpy density $w = R^4(1 - Q^2)/(4\pi G_5)$. On the branch $0 \leq Q^2 < 1$, increasing $Q^2$ reduces the enthalpy density and enhances the damping of both shear and sound perturbations in the long-wavelength limit.

In the charge sector, let $n = n_{\text{ph}}$ denote the equilibrium charge density and $D = \mathcal{D}_{\text{ph}}$ the coefficient in (3.72). Adding the ideal current $nu^\mu$ to (3.71), we find to linear order in the longitudinal channel

$$\delta J^v = \delta n, \quad \delta J^x = n\delta u_x - D(\partial_x \delta n + 3n\,\partial_v \delta u_x).$$

The divergence of the vortical contribution vanishes for constant background coefficients. Charge conservation becomes

$$(-i\omega + Dp_w^2)\delta n + (ip_w n - 3Dn\omega p_w)\delta u_x = 0.$$

Since $p = \varepsilon/3$ for all states, the linearized energy and momentum equations form a closed system for $\delta\varepsilon$ and $\delta u_x$. The full coefficient matrix is block triangular, so its determinant factorizes into sound and charge factors. For $\delta\varepsilon = \delta u_x = 0$, the first two equations are identically satisfied and charge conservation reduces to the diffusion equation

$$\partial_v \delta n - D\,\partial_x^2 \delta n = 0.$$

The system therefore admits a pure charge mode in which charge is redistributed without perturbing the energy density or the fluid velocity. For this mode we find

$$\omega_{\text{ch}} = -iD_{\text{ch}}p_w^2 + O(p_w^4), \quad D_{\text{ch}} = D = \frac{2 - Q^2}{4R(1 - Q^2)}. \tag{3.80}$$

The coefficient in (3.72) is thus the diffusion constant of the charge mode in the Landau frame. All five hydrodynamic modes are damped at sufficiently small nonzero wavenumber for $0 \leq Q^2 < 1$.

The small-wavenumber limit becomes nonuniform as $M \to 0$. At $Q^2 = 1$, the enthalpy density vanishes. The singular transport coefficients signal the breakdown of the expansion and do not imply physically infinite transport. Formally continuing (3.78) and (3.79) to $Q^2 > 1$ predicts growth of transverse and sound perturbations. We do not establish the charge mode in that region.

This analysis does not determine the stability of nonhydrodynamic modes, possible instabilities at finite wavenumber, or causality at short distances. Finite-wavenumber instabilities associated with the Chern–Simons term are known in the conventional charged model [32]. Their possible existence in the phantom model remains open.

# 4. Thermodynamic properties of the phantom brane

The thermodynamic properties of the charged phantom $\text{AdS}_5$ brane follow from the background solution considered in Section 2. The horizon condition and Hawking temperature are

$$M = 1 - Q^2, \tag{4.1}$$

$$T = \frac{R}{2\pi}(2 + Q^2). \tag{4.2}$$

Since the temperature is always positive for $R > 0$ and real $Q$, the charged phantom brane lacks an extremal limit associated with vanishing temperature. This result is consistent with the horizon structure analysis above.

In the thermodynamic normalization adopted in [11] and discussed in Section 3.5, the chemical potential and charge density are

$$\mu = 2\sqrt{3}\,QR. \tag{4.3}$$

$$n_{\text{ph}} = -\frac{\sqrt{3}\, q}{16\pi G_5}. \tag{4.4}$$

Taking into account $q = QR^3$, we obtain

$$\mu n_{\text{ph}} = -\frac{3Q^2R^4}{8\pi G_5}. \tag{4.5}$$

This result is consistent with the thermodynamic relation for a conformal fluid

$$\mu n = 4p - Ts. \tag{4.6}$$

For the phantom brane,

$$p = \frac{MR^4}{16\pi G_5}, \qquad s = \frac{R^3}{4G_5}, \tag{4.7}$$

using (4.1) and (4.2), we obtain

$$4p - Ts = -\frac{3Q^2R^4}{8\pi G_5} = \mu n_{\text{ph}}. \tag{4.8}$$

## 4.1. First law and thermodynamic stability

The energy density from (3.76), taking into account the horizon condition, is

$$\varepsilon = \frac{3}{16\pi G_5}\left(R^4 - \frac{q_0^2}{R^2}\right). \qquad q_0$$

Differentiating with respect to the independent parameters $R$ and, we obtain

$$d\varepsilon = \frac{3}{16\pi G_5}\left[\left(4R^3 + \frac{2q_0^2}{R^3}\right)dR - \frac{2q_0}{R^2}dq_0\right].$$

The expressions for entropy density and charge density ($n = n_{ph}$) imply

$$ds = \frac{3R^2}{4G_5}dR, \qquad dn = -\frac{\sqrt{3}}{16\pi G_5}\,dq_0.$$

Using (4.2) and (4.3), we obtain

$$d\varepsilon = T\,ds + \mu\,dn, \qquad w = Ts + \mu n. \tag{4.9}$$

Thus, the thermodynamic properties of the phantom brane satisfy the first law of thermodynamics and the Euler relation.

Local thermodynamic stability with respect to independent variations of entropy and charge densities requires convexity of the function $\varepsilon(s, n)$. At fixed entropy density, $R = \text{const}$, so (4.3) and (4.4) imply

$$\left(\frac{\partial \mu}{\partial n}\right)_s = -\frac{32\pi G_5}{R^2} < 0. \tag{4.10}$$

The elements of the matrix of second derivatives of the energy with respect to $s$ and n are

$$\varepsilon_{ss} = \frac{2G_5(2 - 5Q^2)}{3\pi R^2},$$

$$\varepsilon_{sn} = \varepsilon_{ns} = -\frac{16\sqrt{3}G_5Q}{3R^2}, \qquad \varepsilon_{nn} = -\frac{32\pi G_5}{R^2}.$$

The determinant of this matrix is

$$\det \begin{pmatrix} \varepsilon_{ss} & \varepsilon_{sn} \\ \varepsilon_{ns} & \varepsilon_{nn} \end{pmatrix} = -\frac{64G_5^2}{3R^4}(2 - Q^2). \tag{4.11}$$

On the positive-mass branch $0 \leq Q^2 < 1$, the determinant is negative; consequently, the matrix eigenvalues have opposite signs.

The isothermal charge susceptibility is defined by

$$\chi_T = \left(\frac{\partial n}{\partial \mu}\right)_T.$$

At fixed temperature

$$R = \frac{2\pi T}{2 + Q^2}.$$

Differentiating $n(Q)$ and $\mu(Q)$ at constant temperature gives

$$\chi_T = -\frac{R^2}{32\pi G_5}\frac{2 - 5Q^2}{2 - Q^2}. \tag{4.12}$$

At $Q^2 = 2/5$ the susceptibility vanishes, and in the region $2/5 < Q^2 < 1$ it becomes positive. However, thermodynamic convexity remains violated owing to (4.10) and (4.11).

Thus, on the positive-mass branch of the phantom brane, the damping of all five long-wavelength hydrodynamic modes established in Section 3.7 coexists with local thermodynamic instability with respect to independent variations of entropy and charge densities.

## 4.2. Dissipative conductivity and charge diffusion

In a charged fluid with conserved momentum, the regular dissipative transport coefficient $\sigma_Q$ must be distinguished from the full electrical conductivity, which includes convective transport [31, 33]. In the absence of an external field, the standard form of the current in the Landau frame is

$$J^\mu = nu^\mu - \sigma_Q T P^{\mu\nu} \partial_\nu(\mu/T) + \xi_{\mathrm{ph}} l^\mu + O(\partial^2).$$

The ideal Euler equation $wa^\mu = -P^{\mu\nu} \partial_\nu p$ and $p = \varepsilon/3$ imply that the gradient combination in (3.71) equals

$$P^{\mu\nu} \partial_\nu n + 3na^\mu = P^{\mu\nu}\left(\partial_\nu n - \frac{n}{w}\partial_\nu \varepsilon\right).$$

For a conformal fluid, $\mu/T$ depends only on $n/\varepsilon^{3/4}$ on the positive-mass branch. Therefore,

$$\partial_\nu(\mu/T) = \left(\frac{\partial(\mu/T)}{\partial n}\right)_\varepsilon \left(\partial_\nu n - \frac{n}{w}\partial_\nu \varepsilon\right).$$

Comparing the two expressions for the current, we obtain the generalized Einstein relation in this channel:

$$D_{\mathrm{ch}} = \sigma_Q T \left(\frac{\partial(\mu/T)}{\partial n}\right)_\varepsilon. \tag{4.13}$$

This is not the relation $D = \sigma_Q/\chi_T$ at arbitrary nonzero density. At fixed $\varepsilon$ (fixed $m_0$), differentiation of the horizon condition gives

$$\left(\frac{\partial R}{\partial q_0}\right)_\varepsilon = \frac{Q}{R^2(2 + Q^2)}, \qquad \left(\frac{\partial Q}{\partial q_0}\right)_\varepsilon = \frac{2M}{R^3(2 + Q^2)}.$$

Using $\mu/T = 4\pi\sqrt{3}Q/(2 + Q^2)$, we find

$$T\left(\frac{\partial(\mu/T)}{\partial n}\right)_{\varepsilon} = -\frac{64\pi G_5 M(2 - Q^2)}{R^2(2 + Q^2)^2}. \tag{4.14}$$

Consequently, the effective susceptibility of the diffusion channel $\chi_{\text{diff}} = [T(\partial(\mu/T)/\partial n)_{\varepsilon}]^{-1}$ is negative for $M > 0$, and comparison of (4.13) with (3.80) yields

$$\sigma_{Q,\text{ph}} = -\frac{R(2 + Q^2)^2}{256\pi G_5(1 - Q^2)^2}. \tag{4.15}$$

Positive diffusion $D_{ch} = \sigma_Q/\chi_{diff}$ results from the negative signs of both coefficients. In the neutral limit, $D = 1/(2R)$, $\chi_T = \chi_{diff} = -R^2/(32\pi G_5)$, $\sigma_Q = -R/(64\pi G_5)$. Negative dissipative conductivity is incompatible with the usual positivity conditions for dissipation [31]. We inferred (4.15) from the constitutive relation. An independent retarded correlator calculation remains open. In the absence of shear, external fields, and vortical contributions, the charge contribution to entropy production is proportional to $\sigma_Q T$ multiplied by the square of the spatial gradient of $\mu/T$. It is therefore negative for a nonzero gradient, directly demonstrating violation of the standard condition of positive entropy production.

# 5. Comparison with the conventional charged $\text{AdS}_5$ brane

Equilibrium thermodynamics of a four-dimensional phantom solution with a planar horizon was studied in [22]. The main properties of the conventional charged $\text{AdS}_5$ brane [11, 12] and the results obtained here for the phantom $\text{AdS}_5$ brane are compared in Table 1.

**Table 1.** Comparison of the properties of conventional and phantom charged $\mathrm{AdS}_5$ branes.

| Quantity | Conventional brane | Phantom brane |
| --- | --- | --- |
| Blackening function $f(r)$ | $1 - \frac{m}{r^4} + \frac{q^2}{r^6}$ | $1 - \frac{m}{r^4} - \frac{q^2}{r^6}$ |
| Horizon condition | $M = 1 + Q^2$ | $M = 1 - Q^2$ |
| Hawking temperature $T$ | $\frac{R}{2\pi}(2 - Q^2)$ | $\frac{R}{2\pi}(2 + Q^2)$ |
| Extremal limit | $Q^2 = 2$ | None |
| Chemical potential $\mu$ | $2\sqrt{3}QR$ | $2\sqrt{3}QR$ |
| Charge density $n$ | $\frac{\sqrt{3}q}{16\pi G_5}$ | $-\frac{\sqrt{3}q}{16\pi G_5}$ |
| Product $\mu n$ | $\frac{3Q^2R^4}{8\pi G_5}$ | $-\frac{3Q^2R^4}{8\pi G_5}$ |
| Tensor function $F_2(\rho, M)$ | $\int_\rho^\infty \frac{p(p^2 + p + 1)\,dp}{(p + 1)(p^4 + p^2 + 1 - M)}$ | $\int_\rho^\infty \frac{p(p^2 + p + 1)\,dp}{(p + 1)(p^4 + p^2 + 1 - M)}$ |
| Spatial current $J^i$ | $-\frac{\sqrt{3}(1 + M^{-1})}{64\pi G_5 R}D_i$ <br> $+\frac{3\kappa q_0^2}{16\pi G_5 m_0}l_i$ | $\frac{\sqrt{3}(1 + M^{-1})}{64\pi G_5 R}D_i$ <br> $+\frac{3k q_0^2}{16\pi G_5 m_0}l_i$ |
| Charge diffusion $D$ | $\frac{2 + Q^2}{4R(1 + Q^2)}$ | $\frac{2 - Q^2}{4R(1 - Q^2)}$ |
| Vortical coefficient $\xi$ | $\frac{3\kappa q^2}{16\pi G_5 m}$ | $\frac{3k q^2}{16\pi G_5 m}$ |

In the table, $\kappa$ denotes the Chern–Simons coefficient of the conventional model [11], and $k$ that of the phantom model. The vortical coefficients are compared using the same local definition of $l_i$ and consistent orientations. When the gauge sources are rescaled by factors of 4 and $-4$, respectively, the coefficients of the cubic term are proportional to $-\kappa$ and $-k$; thus $k = \kappa$ corresponds to their equality in the normalized variables. Once the horizon condition is imposed, $F_1$ and $F_2$ have the same functional form in terms of $\rho$ and $M$, as in (3.40) of [11]; the allowed values of $M$, the relation between $M$ and $Q$, and the prefactors of the radial functions differ. In the current expressions, $D_i = \partial_i q^{(0)} + 3q_0\,\partial_v\beta_i$.

The coincidence of the radial functions is consistent with a formal analytic continuation of the conventional action [11]: $q_{\mathrm{ord}} = iq_{\mathrm{ph}}, \quad A_{\mathrm{ord}} = -iA_{\mathrm{ph}}, \quad \kappa = ik$ at fixed bulk orientation ($i$ is the imaginary unit). This algebraic relation does not establish physical equivalence of the two theories. The independent subject of the present work is transport and stability on the real phantom branch.

## 5.1. Comparison of dimensionless transport properties

For the conventional (subscript ord) and phantom (subscript ph) charged branes, the horizon conditions are

$$M_{\mathrm{ord}} = 1 + Q^2, \quad M_{\mathrm{ph}} = 1 - Q^2,$$

and the respective Hawking temperatures are

$$T_{\mathrm{ord}} = \frac{R}{2\pi}(2 - Q^2), \quad T_{\mathrm{ph}} = \frac{R}{2\pi}(2 + Q^2).$$

The nonextremal branch of the conventional brane corresponds to $0 \leq Q^2 < 2$. At $Q^2 = 2$, an extremal state is reached, at which the Hawking temperature vanishes. The phantom brane has no extremal limit at finite $R > 0$ because its temperature is positive for any real $Q$. Figure 1 compares the two branches.

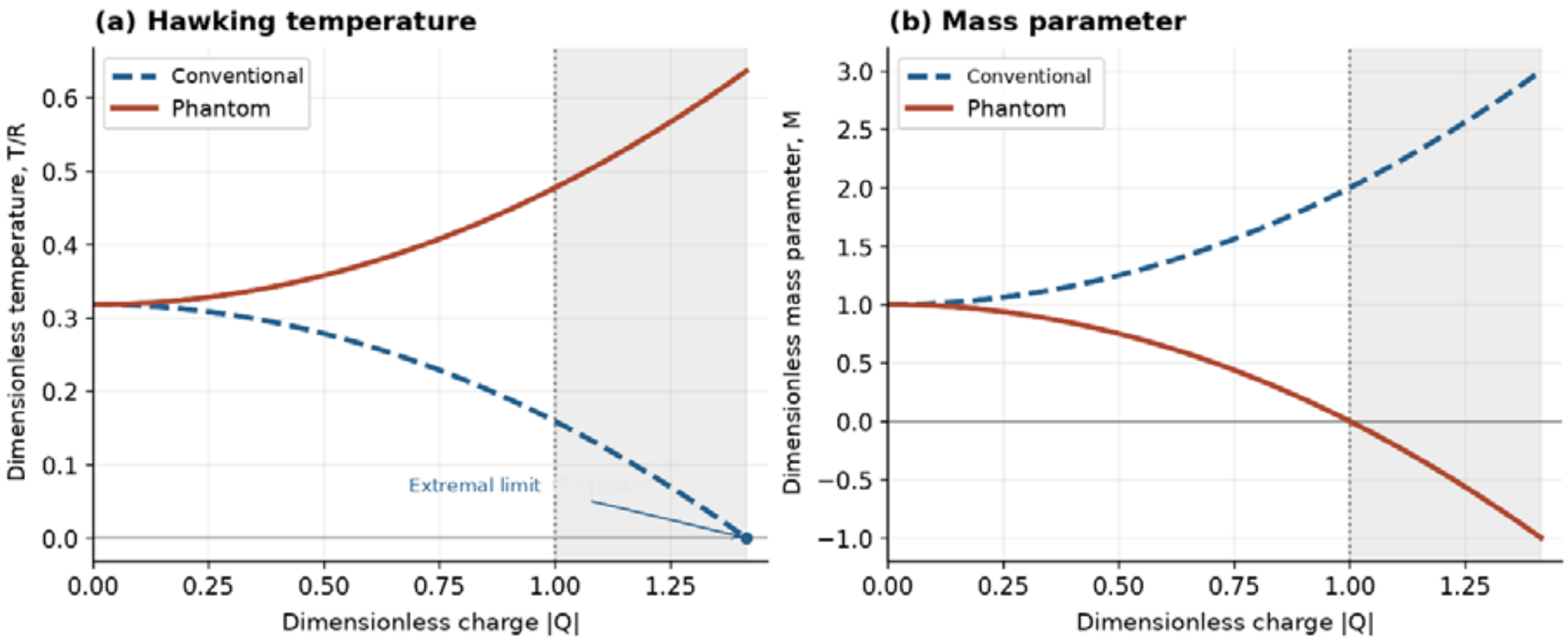

**Figure 1.** Dimensionless temperature $T/R$ (a) and mass parameter $M$ (b) of conventional and phantom branes as functions of the dimensionless charge parameter $|Q|$. The vertical dotted line corresponds to $|Q| = 1$. The shaded region corresponds to negative mass parameter, energy density, and enthalpy of the phantom brane.

Despite the existence of a horizon in the negative-mass region, the subsequent comparative analysis of transport properties is restricted to the positive-mass branch of the phantom brane ($0 \leq Q^2 < 1$).

For the conventional charged brane, the known constitutive relations [11, 12, 14, 15] give the dimensionless transport coefficients

$$RD_{\eta,\text{ord}} = \frac{1}{4(1 + Q^2)},$$

$$R\Gamma_{s,\text{ord}} = \frac{1}{6(1 + Q^2)},$$

$$RD_{\text{ch,ord}} = \frac{2 + Q^2}{4(1 + Q^2)}.$$

The corresponding expressions for the phantom brane are obtained in Eqs. (3.78)–(3.80):

$$RD_{\eta,\text{ph}} = \frac{1}{4(1 - Q^2)},$$

$$R\Gamma_{s,\text{ph}} = \frac{1}{6(1 - Q^2)},$$

$$RD_{\text{ch,ph}} = \frac{2 - Q^2}{4(1 - Q^2)}.$$

At fixed $R$, increasing the absolute value of the charge parameter decreases the transport coefficients of the conventional fluid and increases the corresponding coefficients of the phantom fluid.

To compare at equal ratios of chemical potential to temperature, introduce the dimensionless quantity

$$x = \frac{|\mu|}{T}.$$

In the adopted normalization, for the conventional and phantom branes, respectively, we obtain

$$x_{\text{ord}} = \frac{4\pi\sqrt{3}\,|Q_{\text{ord}}|}{2 - Q_{\text{ord}}^2}, \quad x_{\text{ph}} = \frac{4\pi\sqrt{3}\,|Q_{\text{ph}}|}{2 + Q_{\text{ph}}^2}.$$

On the positive-mass branch of the phantom brane, the ratio $|\mu|/T$ increases monotonically and approaches the finite limiting value as $|Q| \to 1$,

$$x_{\text{max}} = \frac{4\pi\sqrt{3}}{3} \approx 7.255.$$

For the conventional brane, the ratio $|\mu|/T$ increases without bound as extremality is approached. Thus, the comparison is performed over the range $0 \leq x < 4\pi\sqrt{3}/3$ common to both models.

Figure 2 presents the dimensionless momentum diffusion coefficient $TD_\eta$ and charge diffusion coefficient $TD_{ch}$ at equal values of $|\mu|/T$. When the same $T$ and $|\mu|$ are chosen, the horizon radii and dimensionless charge parameters of the two solutions generally differ.

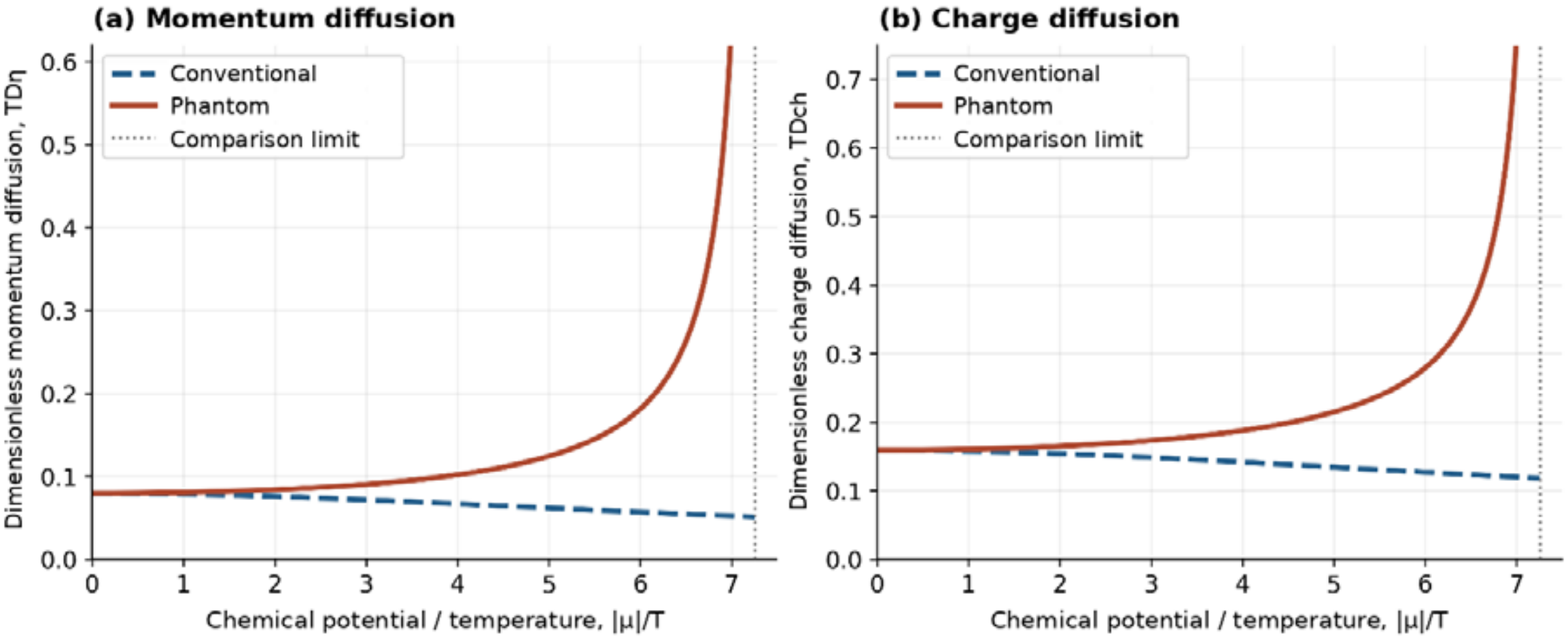

**Figure 2.** Dimensionless momentum diffusion coefficient $TD_\eta$ (a) and charge diffusion coefficient $TD_{ch}$ (b) of conventional and phantom fluids as functions of $|\mu|/T$. The vertical dotted line marks the boundary of the positive-mass branch of the phantom brane. The curves are calculated from analytical expressions rather than experimental data.

As $|\mu|/T$ increases, the dimensionless diffusion coefficients of the conventional fluid decrease, whereas those of the phantom fluid increase. The dimensionless sound attenuation coefficient behaves similarly, since

$$T\Gamma_s = \frac{2}{3} TD_\eta.$$

For further comparison, consider the isothermal charge susceptibility and dissipative conductivity coefficient. The corresponding expressions for the phantom brane are obtained in Eqs. (4.12) and (4.15). Applying an analogous calculation to the conventional charged brane, we obtain

$$\chi_{T,\text{ord}} = \frac{R^2}{32\pi G_5} \frac{2 + 5Q^2}{2 + Q^2},$$

$$\sigma_{Q,\text{ord}} = \frac{R(2 - Q^2)^2}{256\pi G_5(1 + Q^2)^2}.$$

The isothermal susceptibility of the conventional fluid is positive throughout the nonextremal branch, whereas the susceptibility of the phantom fluid changes sign at $Q^2 = 2/5$.

To explain the change in sign of the susceptibility, consider the charge density of the phantom fluid as a function of charge at fixed temperature. Using (4.2), (4.4), and the definition $Q = q/R^3$, we obtain the normalized charge density for $Q \geq 0$:

$$\tilde{n}_{\text{ph}} = \frac{16\pi G_5 n_{\text{ph}}}{\sqrt{3}(\pi T)^3} = -\frac{8Q}{(2 + Q^2)^3}.$$

At fixed temperature, the chemical potential increases monotonically with $Q$ on the branch under consideration, whereas the charge density reaches a minimum at $Q^2 = 2/5$. The isothermal susceptibility vanishes at this point. With further increase in $Q$, the susceptibility becomes positive although the charge density itself remains negative.

Unlike the isothermal susceptibility, the effective susceptibility of the diffusion channel introduced in Section 4.2 remains negative throughout the positive-mass branch of the phantom brane. Equation (4.14) gives

$$\chi_{\text{diff,ph}} = -\frac{R^2(2+Q^2)^2}{64\pi G_5(1-Q^2)(2-Q^2)}.$$

To compare the susceptibilities and dissipative conductivity, we introduce the normalized quantities

$$\tilde{\chi}_T = \frac{32\pi G_5}{R^2}\chi_T, \quad \tilde{\chi}_{\text{diff}} = \frac{32\pi G_5}{R^2}\chi_{\text{diff}},$$

$$\tilde{\sigma}_Q = \frac{256\pi G_5}{R}\sigma_Q.$$

The corresponding curves are shown in Fig. 3.

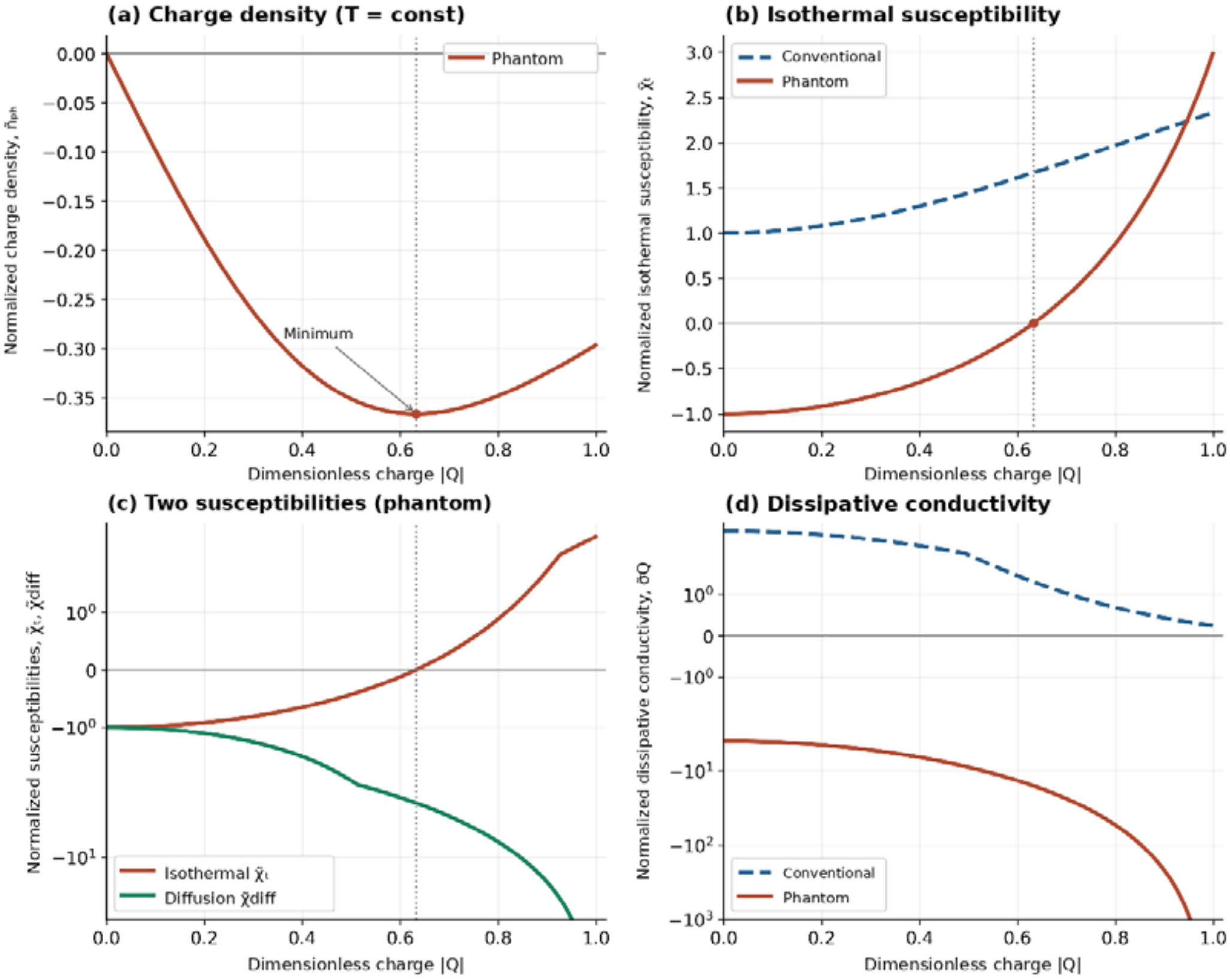

**Figure 3.** Normalized thermodynamic and transport properties as functions of the dimensionless charge parameter $|Q|$: (a) charge density of the phantom fluid at fixed temperature for $Q \geq 0$; (b) isothermal susceptibility of the conventional and phantom fluids; (c) isothermal and diffusion susceptibilities of the phantom fluid; (d) dissipative conductivity of the conventional and phantom fluids. The vertical dotted line corresponds to $|Q| = \sqrt{2/5}$. Panels (c) and (d) use a symmetric logarithmic scale.

The dissipative conductivity of the conventional fluid is positive, whereas that of the phantom fluid remains negative throughout the branch under consideration. According to the generalized Einstein relation (4.13),

$$D_{\text{ch}} = \frac{\sigma_Q}{\chi_{\text{diff}}}.$$

Consequently, positive charge diffusion in the phantom fluid results from the negative signs of both the dissipative conductivity and the diffusion susceptibility. The result does not contradict [25], where the connection between charge diffusion and thermodynamic stability is investigated under the assumption of positive entropy production: this assumption is violated in our model.

Thus, on the positive-mass branch of the phantom brane, the damping of long-wavelength hydrodynamic modes is accompanied by violation of thermodynamic stability conditions and negative dissipative conductivity. The change in sign of isothermal susceptibility at $Q^2 = 2/5$ does not restore thermodynamic stability.

At fixed $R$, as $Q^2 \to 1$, the enthalpy density tends to zero and the diffusion and sound attenuation coefficients formally diverge. At $Q^2 = 1$, the hydrodynamic expansion under consideration degenerates.

# Conclusion

We have constructed a first-order hydrodynamic solution for a charged phantom $\mathrm{AdS}_5$ brane in Einstein–Maxwell–Chern–Simons theory. Reversing the sign of the Maxwell term changes the relation between the mass and charge parameters and eliminates the extremal limit at finite positive horizon radius. We obtained regular solutions in the scalar, vector, and tensor sectors, as well as the global first-order metric and gauge field on the positive-mass branch.

We determined the boundary stress-energy tensor, charge current, and transport coefficients. The conformal equation of state, sound speed $c_s = 1/\sqrt{3}$, and shear viscosity to entropy density ratio $\eta_s/s = 1/(4\pi)$ are preserved. For equal $R$ and $0 < |Q| < 1$, the momentum diffusion, charge diffusion, and sound attenuation coefficients of the phantom fluid exceed the corresponding coefficients of the conventional fluid.

On the positive-mass branch $M > 0$, all five hydrodynamic modes are damped at sufficiently small nonzero wavenumbers despite violation of local thermodynamic convexity. The isothermal charge susceptibility changes sign at $Q^2 = 2/5$, whereas the diffusion susceptibility and dissipative conductivity remain negative. In accordance with the generalized Einstein relation, the negative signs of both quantities are consistent with positive charge diffusion.

The results establish linear long-wavelength stability of the hydrodynamic modes but do not demonstrate full dynamical stability or physical viability of the phantom model. Investigation of the complete quasinormal mode spectrum and an independent calculation of the response to an external field are beyond the scope of the present work. The phantom sign of the kinetic term also precludes a conclusion that the boundary theory is unitary.

## Use of computational tools

The authors used OpenAI ChatGPT to assist with manuscript preparation and English translation, and to develop scripts for symbolic checks of the equations. The checks were carried out with SymPy.